# Grey Swan Tropical Cyclone Risk in an AI Climate Emulator

Jing-Yi Zhuo[1]*, Gabriel A. Vecchi[1,2], and Wenchang Yang[2]

[1]The High Meadows Environmental Institute, Princeton University, Princeton, NJ, USA.

[2]Department of Geosciences, Princeton University, Princeton, NJ, USA.

*Corresponding author: jzhuo@princeton.edu

## Abstract

The risk of catastrophic tropical cyclones (TCs) is difficult to estimate from just a few decades of observations. Here we use an AI climate emulator (ACE2) to generate 300 alternative histories of the past four decades, yielding 12,000 simulation years. Although ACE2 was not designed for TCs, it reproduces observed TC activity as well as or better than two widely used TC hazard models, and its estimates of global population exposure and wind loss are close to those derived from observed tracks. We find that storm intensity alone does not reliably identify the most damaging storms, whose impacts depend strongly on where damaging winds encounter people and assets. Small shifts in track, driven by atmospheric variability, can therefore lead to vastly different impacts from storms in nearly identical states. Revisiting historical catastrophes through simulated storm analogs reveals plausible “grey swan” scenarios in which damaging winds reach cities the original storms missed. The Katrina analog can bring hurricane-force winds to Houston and produces 19 times the loss estimated from Katrina’s historical track. Large AI ensembles can thus identify disasters that coastal communities have not yet experienced and estimate their likelihood.

# 1 Introduction

Tropical cyclones (TCs) are among the most destructive natural hazards, threatening lives, economies, and ecosystems in coastal regions worldwide. Hurricane Andrew (1992) struck southern Miami-Dade County as a Category 5 hurricane and was then the costliest natural disaster in US history (Rappaport, 1993; Landsea et al., 2004). Hurricane Katrina (2005) killed nearly 1,400 people and caused an estimated US$125 billion in damage (Knabb et al., 2005, updated 2023). Both storms reshaped how the United States prepares for TCs. Andrew prompted insurers to adopt catastrophe models and Florida to strengthen its building codes (Grossi & Kunreuther, 2005; Simmons et al., 2018), while Katrina led to the rebuilding of New Orleans’ flood defenses (USACE, 2012).

Societies prepare for the disasters they remember (Meyer & Kunreuther, 2017; Woo, 2019). But how well does the past capture the disasters that are possible? Reliable global observations of TCs span only about four decades of the satellite era (Knapp et al., 2010; Schreck et al., 2014), whereas the return period of a major hurricane strike at a given location can range from decades to centuries (Keim et al., 2007). Moreover, the observed record is just one of many histories that the same climate could have produced. Even under the same ocean conditions, atmospheric variability can alter TC tracks and landfall locations (Mei et al., 2014). Had Andrew made landfall just 16 km farther north, it could have devastated downtown Miami (NOAA, 1993). A city spared so far may simply have been lucky, and the worst disaster in memory may be far from the worst that could have occurred. Such physically plausible but historically unobserved disasters have been termed grey swans (Lin & Emanuel, 2016).

Identifying grey swans and estimating their likelihood require a much larger sample of TCs than the historical record provides. Two complementary approaches have been used to explore such events. Synthetic TC models, such as the MIT model (Emanuel et al., 2006), CHAZ (Lee et al., 2018), PepC (Jing & Lin, 2020) and STORM (Bloemendaal et al., 2020), generate thousands of years of storms and have revealed hazards beyond the historical record (Lin & Emanuel, 2016; Heinrich et al., 2026). These models, however, typically represent genesis, track and intensity through separate statistical or physical components, rather than simulating storms within an atmosphere that evolves with them. Event-based studies explore how historical storms could have unfolded differently by perturbing atmospheric initial conditions in weather prediction models (Ciullo et al., 2021; Hakim & Agrawal, 2026). The likelihood of these alternative outcomes, however, often remains unclear.

Data-driven atmospheric models now make it feasible to simulate many alternative histories of the same climate. Models such as NeuralGCM (Kochkov et al., 2024) and ACE2 (Watt-Meyer et al., 2025) run orders of magnitude faster than the general circulation models traditionally used to simulate TCs (Zhao et al., 2009; Murakami et al., 2015), and they reproduce the observed distribution, frequency and interannual variability of TCs (e.g., Zhang et al., 2025; Chien et al., 2026; Levin et al., 2026). In these simulations, TCs evolve together with the surrounding atmosphere, and the frequency of rare outcomes across ensemble members provides an estimate of their likelihood. Recent studies have begun to use such models for TC hazard assessment (Jing et al., 2024; Gao & Xi, 2026), but their potential for identifying grey swans and assessing their impacts remains largely unexplored.

Here we use a global TC event set derived from 300 ACE2 simulations of 1981–2020, each forced by observed sea surface temperatures and sea ice, yielding 12,000 simulated years (Zhuo et al., 2027). We first evaluate simulated TC activity against observations and two widely used synthetic TC models. We then map global population exposure and wind loss and ask how often the most damaging storms are also the most intense. Finally, we revisit landmark storms using simulated analogs matched two days before landfall to identify the grey swans they could have become, and estimate the likelihood and severity of these alternative outcomes.

# 2 Results

## 2.1 ACE2 as a TC hazard model

ACE2 is known to produce TCs with a realistic geographic distribution (e.g., Watt-Meyer et al., 2025; Chien et al., 2026), but its performance relative to synthetic TC models remains largely unexplored. Here we benchmark the ACE2 TC event set against IBTrACS and two widely used statistical–dynamical downscaling models, CHAZ and MIT, using nine metrics of TC climatology, landfall and ENSO response. ACE2 performs as well as or better than both models on all nine metrics, with statistically significant improvements on seven (Fig. 1).

ACE2’s advantage is most pronounced at landfall. It more accurately reproduces the spatial distribution of landfalls, with a location error of 39%, compared with 55% for CHAZ and 115% for MIT. It also better captures regional rates of first landfall and has the smallest error in landfall intensity (4.4 m $s^{-1}$, compared with 6.1 and 7.3 m $s^{-1}$, respectively). Beyond landfall, ACE2 has the smallest errors in annual storm frequency and track density and best captures interannual variability in storm counts (mean correlation of 0.45, compared with 0.38 and 0.30, respectively). Detailed comparisons for each metric are provided in Zhuo et al. (2027).

This agreement extends to estimates of population exposure and wind loss. We apply the same wind and impact models to ACE2 and IBTrACS tracks over 2002–2020, when gale-force wind radii are reported in all TC basins (Fig. 2). In ACE2, an average of 559 million people per year are exposed to gale-force winds (≥17.5 m $s^{-1}$), and annual wind losses average US$55.5 billion. These estimates are 94% and 90% of the corresponding IBTrACS-based estimates (594 million people and US$62 billion, respectively). The two global hazard maps have a spatial correlation of 0.91.

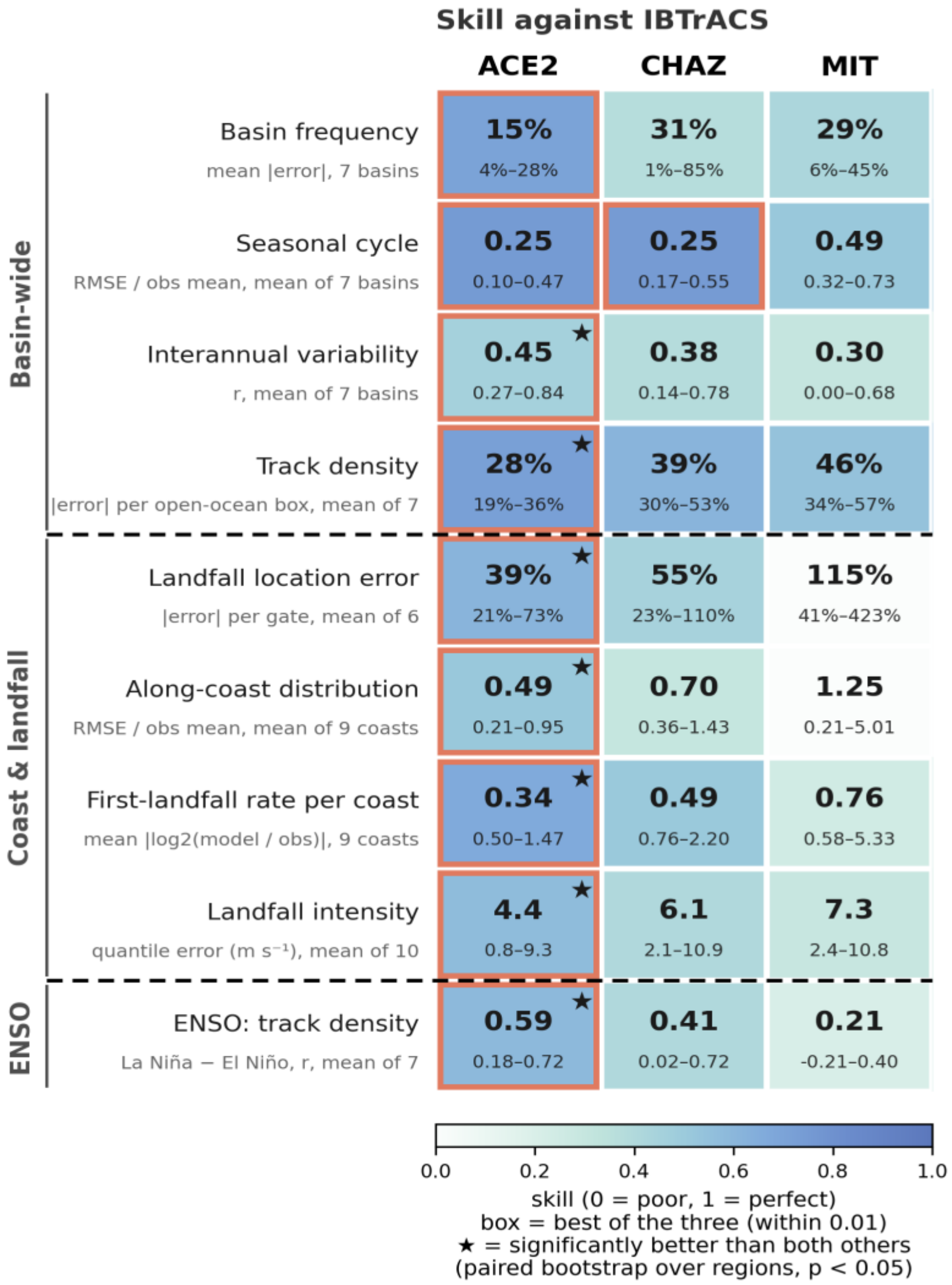

**Fig. 1. Skill of ACE2, CHAZ and MIT against IBTrACS.** Rows are nine metrics of TC climatology, landfall and ENSO response. Numbers give the mean over basins or coasts (range below), and color gives the skill from 0 (poor) to 1 (perfect). Boxes mark the best model in each row and stars a model significantly better than both others ($p < 0.05$).

## 2.2 Global patterns of TC risk

TC impacts are distributed far more unevenly across the globe than TC activity itself. Although nearly a third of all TCs form in the Southern Hemisphere, 98% of global population exposure occurs in the Northern Hemisphere in both datasets. Wind losses are similarly concentrated, with the Northern Hemisphere accounting for 99% of IBTrACS-based losses and 92% of ACE2-based losses (Fig. 2). This hemispheric asymmetry reflects the relatively sparse populations and lower concentrations of assets along many TC-prone coasts in the Southern Hemisphere.

Where TCs expose the most people differs from where they cause the greatest economic losses. East Asia and the western North Pacific account for 70% of global population exposure, whereas the Americas account for 58% of global wind loss in the IBTrACS-based estimates (Fig. 2g, h). The US Atlantic and Gulf coasts alone sustain an estimated US$29 billion in annual wind losses. This geographical contrast partly reflects differences in asset values per capita. A storm striking Bangladesh or the Philippines can expose more people than a storm of comparable intensity striking the United States, yet cause smaller losses. Wind loss thus captures only one dimension of the societal burden of TCs (Peduzzi et al., 2012; Geiger et al., 2016).

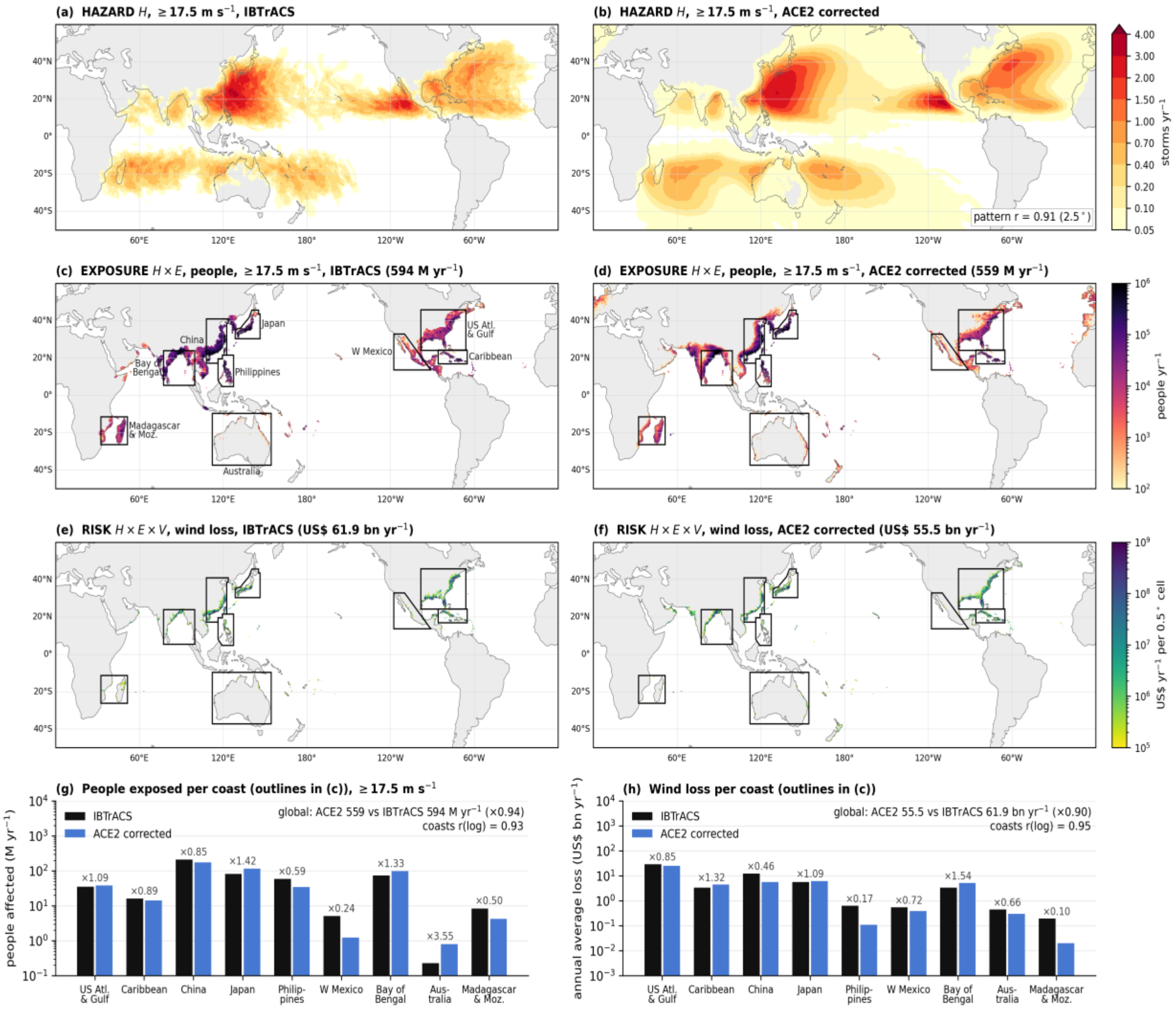

**Fig. 2. TC hazard, exposure and wind loss**, IBTrACS (left) and ACE2 (right). (a, b) Storms per year bringing gale-force winds ($\geq 17.5$ m $s^{-1}$) to each 0.5° cell. (c, d) People exposed to such winds per year. (e, f) Annual average wind loss. (g) Exposure and (h) wind loss in nine coastal regions, IBTrACS (black) and ACE2 (blue), with the ACE2/IBTrACS ratio above each pair.

## 2.3 From extreme winds to extreme impacts

Because population and assets are geographically concentrated, TCs of similar intensity can have very different impacts. We examine the 59,815 TCs in ACE2 and 304 in IBTrACS that brought hurricane-force winds ($\geq 33$ m $s^{-1}$) to populated land. Peak wind speed over populated land explains only 14% of the variance in log population exposure and 13% in log wind loss in ACE2, and 6–7% in IBTrACS (Fig. 3a, b). For a given peak wind speed, wind loss can vary by about three orders of magnitude.

Figure 3c shows that exposure and loss are also far more heavy-tailed than wind speed. The 99th percentile of peak wind speed is only 1.6 times its median, whereas those of exposure and loss are 80 and 300 times their medians in ACE2 (40 and 210 in IBTrACS). Consistent with these heavy tails, impacts are concentrated in a few TCs. In ACE2, the costliest 1% of TCs account for 35% of total wind loss (33% in IBTrACS), and the 1% exposing the most people account for 15% of total exposure (Fig. S1). These heavy tails arise from the uneven distribution of people and assets across TC footprints and, for loss, are further amplified by the nonlinear dependence of damage on wind speed (Czajkowski & Done, 2014; Eberenz et al., 2021).

Because these tails are set by where TCs strike rather than how strong they are, the highest-impact TCs are often not the strongest. Comparing the top 1% of TCs ranked by each metric, the costliest do tend to be stronger, with a median peak wind speed over populated land of 54 m $s^{-1}$ versus 41 m $s^{-1}$ for all TCs. Yet only 11% of them are also among the strongest, and this overlap falls to 3% for the TCs with the largest exposure. Conversely, the strongest TCs account for just 6% of total wind loss and 2% of total exposure. Selecting extreme events and assessing their risk by intensity alone would therefore miss most of the storms with the greatest societal impacts.

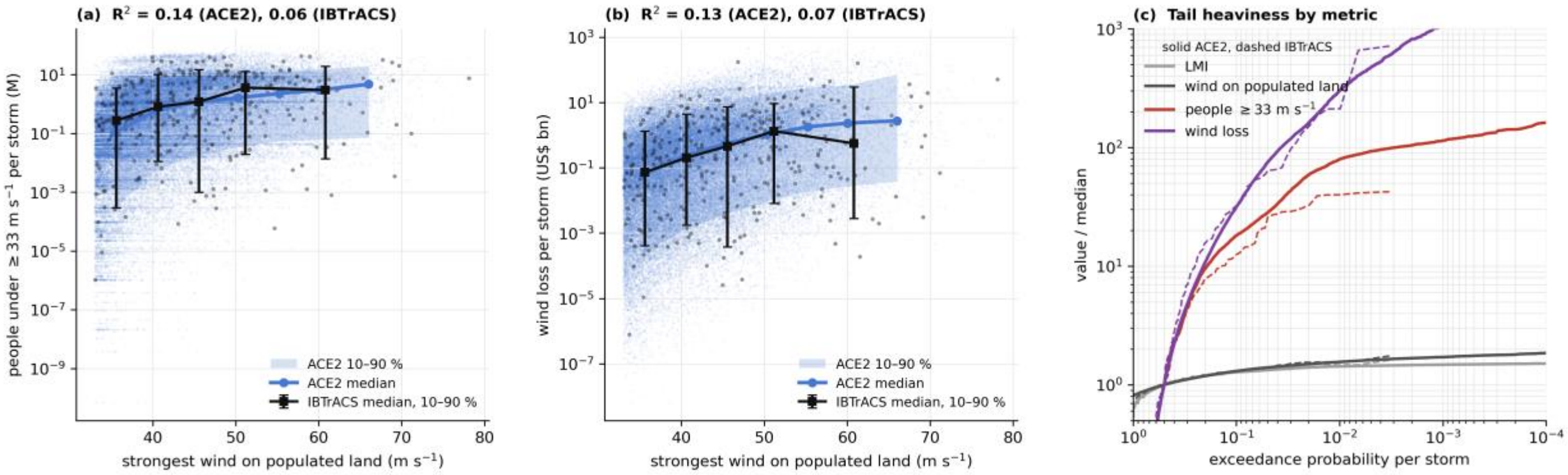

**Fig. 3. TC intensity versus impact.** (a) Population exposed to hurricane-force winds and (b) wind loss for each storm that brought such winds to populated land, against its peak wind speed over populated land, in ACE2 (blue) and IBTrACS (black). Lines show medians and 10–90% ranges. Storms of similar intensity differ in impact by orders of magnitude. (c) Exceedance curves of intensity and impact metrics, each relative to its median. Intensity is light-tailed, while exposure and loss are heavy-tailed.

## 2.4 Grey swan TCs in alternative histories

Because TC impacts depend strongly on where storms strike, a small shift in track can turn a damaging storm into a grey swan. Such near misses leave little trace in the loss record and can even lower perceived risk (Dillon et al., 2011). Downward counterfactuals, which ask how past events could have turned out worse, can expose this hidden risk (Shepherd et al., 2018; Woo, 2019), but without probabilities they are difficult to use for planning.

We estimate these probabilities by revisiting three landmark TCs, Katrina (2005), Irma (2017) and Lekima (2019), through their ACE2 analogs. An analog is a simulated TC resembling the historical storm in location, intensity and season two days before its main landfall (Methods). We identify 627 analogs of Katrina, 95 of Irma and 3,380 of Lekima.

Despite their similarity two days before landfall, the analogs of each historical TC fan out toward different cities (Fig. 4a, d, g), with widely varying consequences (Fig. 4b, e, h). Katrina's analogs strike Houston in 4% of cases, with a median wind loss 2.9 times Katrina's. Irma's analogs strike Miami in 23% of cases, with a median wind loss three times Irma's. Lekima made landfall about 320 km south of Shanghai, yet 3% of its analogs strike the city, with a median population exposure of 31 million and a median wind loss three times Lekima's.

All three historical TCs could have caused substantially greater wind losses (Fig. 4c, f, i). About one in eight Katrina analogs, one in three Irma analogs and one in fifteen Lekima analogs cause greater wind losses than their historical counterparts. The costliest Katrina analog turns west into Houston, producing US$206 billion in wind losses, 19 times Katrina's. The costliest Irma analog strikes Miami, Tampa and Orlando, producing US$375 billion in losses, seven times Irma's. The most damaging Lekima analogs strike Shanghai and Ningbo, producing 12 times Lekima's wind loss, or sweep across the Yangtze River Delta, exposing up to 78 million people. These are grey swans, physically plausible disasters far beyond any in the record, each with an estimated probability. These worst cases are conservative, because they exclude storm surge and rainfall.

The risk overlooked by the historical record extends beyond these three TCs. Across the ACE2 ensemble, a typical 40-year record misses about one in six of the 23 major metropolitan areas with a hurricane-force strike return period of 50 years or less (9–35% across realizations, Fig. S2). In Shanghai, home to nearly 25 million people, winds reconstructed from IBTrACS tracks peaked at just 28 m $s^{-1}$ during 1981–2020, although ACE2 gives the city an 84% chance of at least one hurricane-force strike over that period. Lekima’s analogs illustrate how narrowly Shanghai escaped in 2019. Just five years later, Typhoon Bebinca became the strongest TC to make landfall there since 1949 (Bai et al., 2026). Alternative histories of past TCs can thus reveal where the record understates risk before a disaster does.

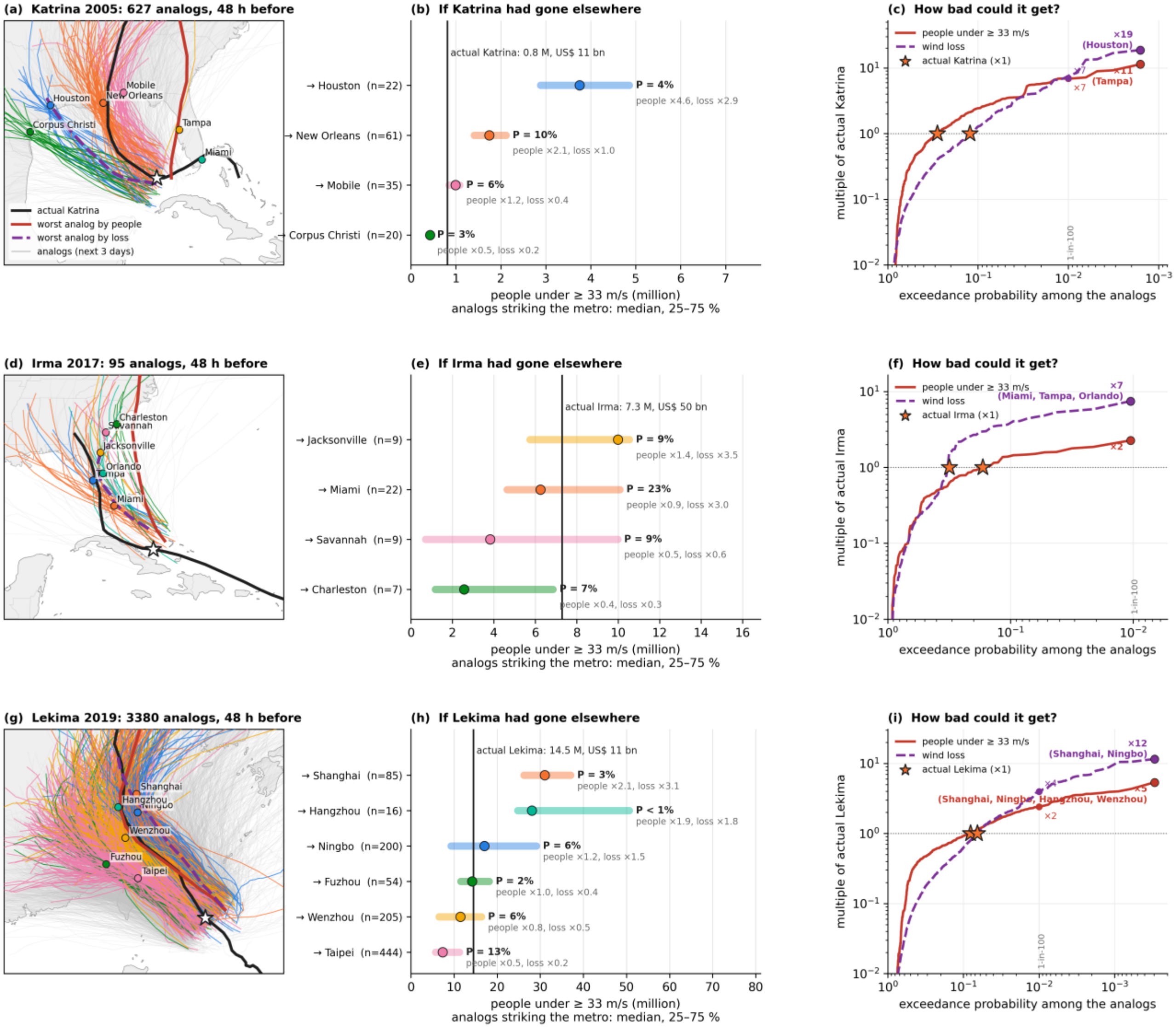

**Fig. 4. Simulated analogs of three landmark TCs.** Rows show Katrina (2005; a–c), Irma (2017; d–f) and Lekima (2019; g–i). (a, d, g) Observed track (black) and the next three days of its ACE2 analogs, coloured by the city they strike with hurricane-force winds. The star marks the observed state two days before landfall. The analog exposing the most people is shown in red, and the costliest in purple dashed. (b, e, h) For each city the observed TC did not strike, the probability that an analog strikes it and the population exposed when it does (median and interquartile range), with exposure and loss relative to the observed TC (vertical line). (c, f, i) Exceedance curves of exposed population (red) and wind loss (purple dashed) across analogs, as multiples of the observed TC (stars). Dots mark the 1-in-100 and worst analogs, labelled with the cities the worst analogs strike.

# 3 Discussion

Our results suggest that the historical record can substantially underrepresent catastrophic TC risk. Across 300 alternative histories of the past four decades, TCs of similar intensity produce vastly different impacts, and some of the most destructive TCs in recent memory have plausible counterparts with wind losses an order of magnitude greater. Cities that have escaped hurricane-force winds for decades, such as Shanghai, may nonetheless face a substantial risk of being struck. Such disasters can arise from atmospheric variability alone, without a change in the underlying climate.

Large AI climate ensembles offer a new way to identify grey swans and estimate their likelihood. Previous studies have used synthetic TC models to identify hazards beyond the historical record (Lin & Emanuel, 2016; Heinrich et al., 2026) and event-based counterfactuals to explore how historical storms could have unfolded differently (Ciullo et al., 2021; Hakim & Agrawal, 2026). By sampling many realizations of the same climate, our approach links these two perspectives. The same ensemble that estimates Houston’s long-term hurricane risk can also reveal how often storms resembling Katrina two days before landfall reach the city and how severe their impacts can be.

Our analysis has several limitations. Even after bias correction, ACE2 underestimates the frequency of strong winds reaching populated land, particularly in the western North Pacific, contributing to lower estimates of exposure and wind loss in regions such as the Philippines (Fig. 2g, h). Our assessment excludes storm surge and rainfall-induced flooding, both major contributors to TC losses. Although ACE2 simulates precipitation, its ability to reproduce TC rainfall remains uncertain. As in other TC risk models, combining TC hazard with population and asset data can introduce biases into estimates of population exposure and wind loss, respectively. Wind loss estimates also depend on the choice of vulnerability functions.

Here we focus only on disasters possible under the climate of the recent past. Extending this framework to future climates could reveal how changes in TC activity, population distribution and coastal development reshape the likelihood and severity of grey swans. Comparing analogs that follow different tracks could help identify the atmospheric steering patterns that turn near misses into catastrophic landfalls. Higher-resolution AI climate emulators such as HiRO-ACEv2 (Kwa et al., 2026), coupled with storm surge and flood models (Zhang et al. 2027), could enable a more complete assessment of compound coastal hazards. Even today, alternative histories can help coastal communities identify overlooked risks and test their preparedness against disasters beyond local experience. The disasters that shape preparedness need not be limited to those that have already occurred.

# Materials and methods

## ACE2 TC event set

ACE2 (Watt-Meyer et al., 2025) is an autoregressive AI emulator of the global atmosphere trained on the ERA5 reanalysis (Hersbach et al., 2020), with a 1° horizontal grid and a 6-hour time step. We run the published ACE2-ERA5 checkpoint in an AMIP-style configuration, forced by observed sea surface temperature, sea-ice concentration, atmospheric $CO_2$ and insolation. Because ACE2 is deterministic, the 300 ensemble members differ only in their initial atmospheric states. Each member covers 1980–2020, and the first year is discarded as spin-up, giving 300 alternative histories of 1981–2020, or 12,000 simulated years.

TCs are detected and tracked with TempestExtremes (Ullrich & Zarzycki, 2017; Ullrich et al., 2021), following criteria adapted from Chien et al. (2026). Simulated maximum wind speed ($V_{max}$) is bias-corrected by quantile mapping against IBTrACS v04r01 (Knapp et al., 2010), conditioned on basin and latitude. A TC begins at its first fix with corrected $V_{max} \geq 17.5$ m $s^{-1}$. Because ACE2, like other relatively coarse models, produces too few TCs, each storm forming in basin $b$ receives the frequency weight $f_b = N_{\text{obs},b} / N_{\text{ACE2},b}$, the ratio of the observed to the simulated mean annual TC count in that basin. This matches the observed mean frequency in each basin while retaining the simulated interannual variability, seasonality and spatial distribution. All ACE2 statistics in this study (rates, percentiles, shares and probabilities) are $f_b$-weighted, whereas IBTrACS storms are unweighted.

## Benchmark TC risk models and skill metrics

We compare ACE2 with two statistical–dynamical downscaling models widely used for TC risk, CHAZ (Lee et al., 2018) with 60 members for 1981–2019, and the MIT model (Emanuel et al., 2006) with 12 members for 1981–2020, both driven by ERA5. Like ACE2, both follow the observed large-scale environment, so all three can be compared with IBTrACS year by year. All archives use the same storm definition and the same basin frequency weighting. Skill is measured with nine metrics (Fig. 1): annual frequency, seasonal cycle, interannual variability and open-ocean track density by basin; landfall location, along-coast distribution, first-landfall rate per coast and landfall intensity; and the La Niña minus El Niño track-density pattern, with ENSO phase from the Oceanic Niño Index (±0.5 °C). Each metric is computed per basin, coast or landfall region and converted to a skill between 0 (poor) and 1 (perfect). A model is significantly better than both others in a row when it outperforms them in at least 95% of 10,000 paired bootstrap resamples of the regions. Full definitions and per-region values are given in Zhuo et al. (2027).

## Wind footprints, exposure and wind loss

The wind field of each storm is reconstructed at every 6-hourly fix with the radial wind profile of Chavas et al. (2015), with the radius of maximum wind estimated from $V_{max}$ and the radius of gale-force winds (R17) following Chavas and Knaff (2022). For ACE2 storms, R17 is obtained by quantile mapping the simulated outer size to observed R17. An asymmetry due to storm translation is added following Lin and Chavas (2012). The footprint of a storm is the maximum wind it brings to each 0.5° cell over its lifetime. IBTrACS storms are processed in the same way using observed R17, so that differences between the two data sets isolate biases in the simulated storms. Impact analyses therefore use 2002–2020, when R17 is reported in all TC basins.

Following the CLIMADA approach (Aznar-Siguan & Bresch, 2019), population is taken from HYDE 3.3 for 2015 (Klein Goldewijk et al., 2017; Klein Goldewijk, 2023) and asset values from LitPop for 2018 (Eberenz et al., 2020), both on the 0.5° grid and held fixed for all years. Exposed population is the population of cells whose footprint wind reaches 17.5 m $s^{-1}$ (Fig. 2) or 33 m $s^{-1}$ (Figs. 3 and 4, Figs. S1 and S2). Wind loss in each cell is its asset value multiplied by the damage fraction of Emanuel (2011), $f(V) = v^3 / (1 + v^3)$, where $v = \max(V - V_{\text{thr}}, 0) / (V_{\text{half}} - V_{\text{thr}})$, $V_{\text{thr}} = 25.7$ m $s^{-1}$ and $V_{\text{half}}$ is a regional half-damage wind speed calibrated to reported damages following Eberenz et al. (2021). Annual average exposure and loss are the frequency-weighted sums over storms divided by the number of simulated years. Exposure and loss are aggregated into the nine coastal regions of Fig. 2g, h. Storm surge and rainfall are not included, so all losses are partial.

## Intensity versus impact

For Fig. 3 and Fig. S1 we select all TCs in 2002–2020 that bring hurricane-force winds (≥33 m $s^{-1}$) to at least one populated 0.5° cell, yielding 59,815 TCs in ACE2 and 304 in IBTrACS. For each TC we compute three metrics: its peak wind speed over populated land (the maximum footprint wind over cells with nonzero population), the population exposed to hurricane-force winds and its wind loss. The fraction of variance explained ($R^2$) is from a linear least-squares fit of the logarithm of exposure or loss on peak wind speed. Medians and 10–90% ranges in Fig. 3a, b are computed in 5 m $s^{-1}$ bins of peak wind for ACE2 and in wider bins containing at least 10 TCs for IBTrACS.

Exceedance curves (Fig. 3c) show the weighted fraction of TCs exceeding each value of a metric, normalized by the median of that metric. Concentration curves (Fig. S1) rank TCs from largest to smallest by each metric and show the cumulative share of the total carried by the largest TCs as a function of the cumulative fraction of TCs. The share of the top 1% is read from these curves. To compare rankings, we identify the top 1% of ACE2 TCs by peak wind, exposure and loss separately, and compute the fraction of the TCs in one group that also belong to another, and the share of total exposure and loss carried by each group.

## Landmark TC analogs

For each landmark TC (Katrina, 2005; Irma, 2017; Lekima, 2019), the matching state is its IBTrACS fix 48 h before its closest approach to the major city of its main landfall. An analog is any ACE2 storm, from any of the 300 members and any year in 1981–2020, with a fix within 300 km of the observed position, within ±15 days of its day of year and with $V_{\text{max}}$ no weaker than the observed value minus 15 kt. This yields 627 analogs of Katrina, 95 of Irma and 3,380 of Lekima. Because analogs are drawn from the freely evolving ensemble rather than initialized from the observed storm, their relative frequencies estimate the conditional probabilities of different outcomes given a storm in that state, within the climate of 1981–2020.

From the matching fix onward, each analog follows its own simulated weather. Exposure and wind loss are counted only for cells reached at or after the matching time, for the analogs and the observed TC alike, and are expressed as multiples of the observed TC's impact over the same period. A city is struck when the footprint wind at the 0.5° cell containing its centre reaches 33 m $s^{-1}$. Strike probabilities are the $f_b$-weighted fraction of analogs that strike a city. The 1-in-100 analog in Fig. 4c, f, i is the analog exceeded by 1% of analogs.

These results are robust to the analog definition. Changing the search radius to 200 or 400 km, the date window to ±7 or ±30 days, or the intensity tolerance to 10 or 20 kt changes the number of analogs by up to a factor of two, but the strike probabilities remain between 3.0% and 3.6% for Houston, 20% and 30% for Miami and 1.9% and 2.5% for Shanghai, and the costliest analogs remain 14–19, 5.5–8.4 and 12–13 times the wind losses of Katrina, Irma and Lekima, respectively. We also test the reliability of the analog distributions using all observed TCs that brought hurricane-force winds to populated land in the North Atlantic (127) and western North Pacific (293) during 1981–2020. If the analogs are reliable, the percentile of each observed outcome among its analogs should be uniformly distributed. This holds in the North Atlantic (Kolmogorov–Smirnov $p = 0.14$ for exposure and 0.52 for loss). In the western North Pacific the observed outcomes sit high among their analogs (mean percentile 0.60), consistent with the underestimated landfall intensity of ACE2 there, so the worst cases are conservative.

## At-risk cities missed by the historical record

We consider all metropolitan areas with at least 1 million people in TC-prone regions. For each city, the annual rate of hurricane-force strikes (footprint wind $\geq 33$ m $s^{-1}$ at the cell of its centre) is estimated from the full 300-member ensemble, and a city is considered at risk if this rate is at least once in 50 years (23 cities) or once in 100 years (30 cities). In a perfect-model test, each ACE2 member is treated in turn as the historical record, and we count the fraction of at-risk cities that it never strikes in records of 20 to 320 years (Fig. S2c). The probability of at least one strike in 40 years shown in Fig. S2a, b uses the frequency-calibrated ACE2 rates. For cities never struck in 1981–2020, the strongest observed wind is taken from the IBTrACS-based footprints and compared with the 1-in-10 strongest 40-year maximum across ACE2 members (Fig. S2d).

## Acknowledgments

J.-Y.Z., G.A.V., and W.Y. are partially support from the Heising-Simons Foundation. We thank Gabriel A. Rios and Gregory J. Hakim for insightful discussions, and Pedro L. Espino for technical assistance with the computational infrastructure.

**Competing interests:** The authors declare that they have no competing interests.

# SUPPLEMENTARY MATERIALS

This file includes Figs. S1 and S2.

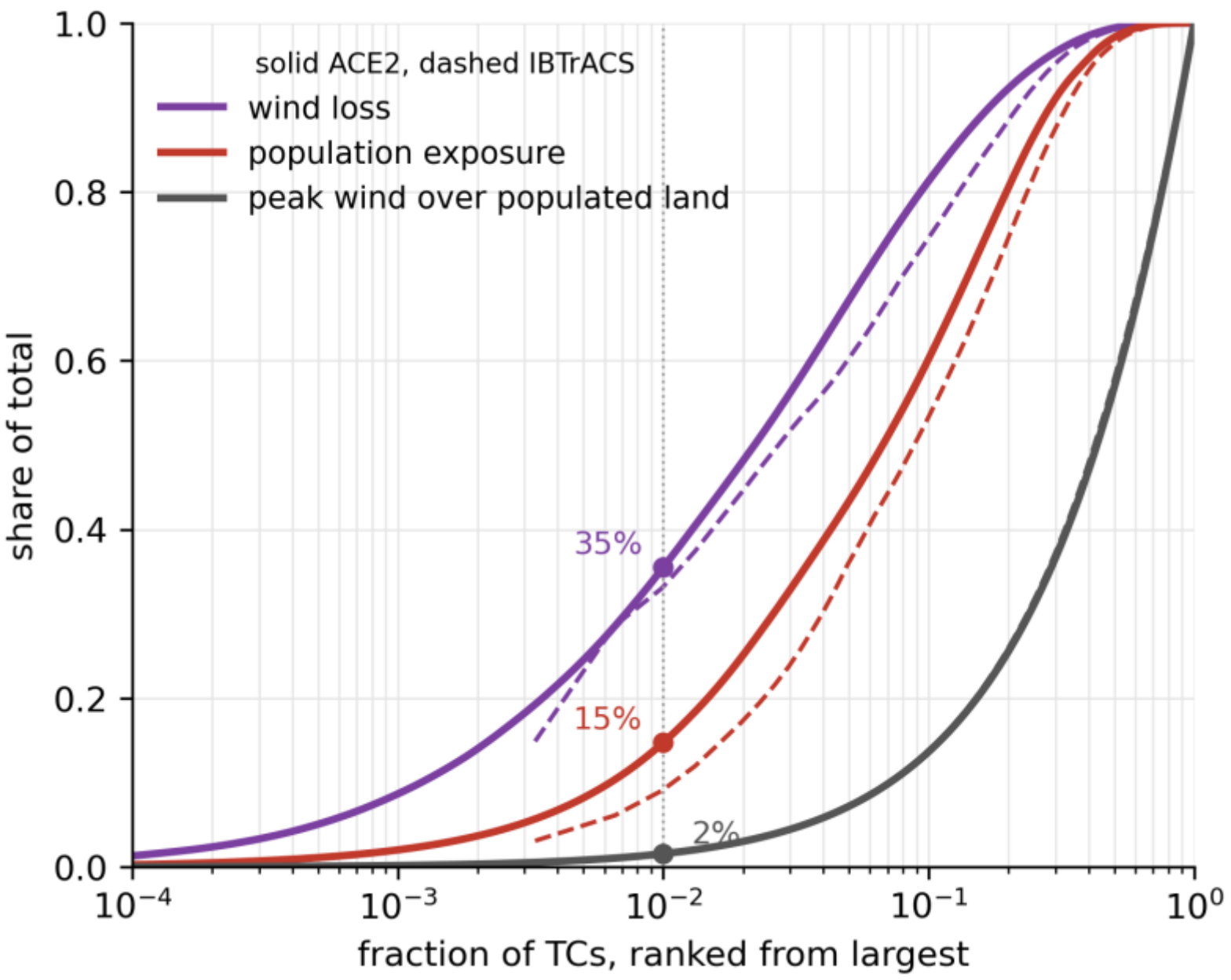

**Fig. S1. Concentration of TC impacts.** Share of the total carried by the largest TCs, as a function of the fraction of TCs ranked from largest to smallest, for wind loss (purple), population exposed to hurricane-force winds (red) and peak wind speed over populated land (grey), in ACE2 (solid, $f_b$-weighted) and IBTrACS (dashed). TCs are those of Fig. 3, which brought hurricane-force winds ($\geq 33$ m $s^{-1}$) to populated land in 2002–2020. The dotted line marks the top 1% of TCs, with the ACE2 shares labelled.

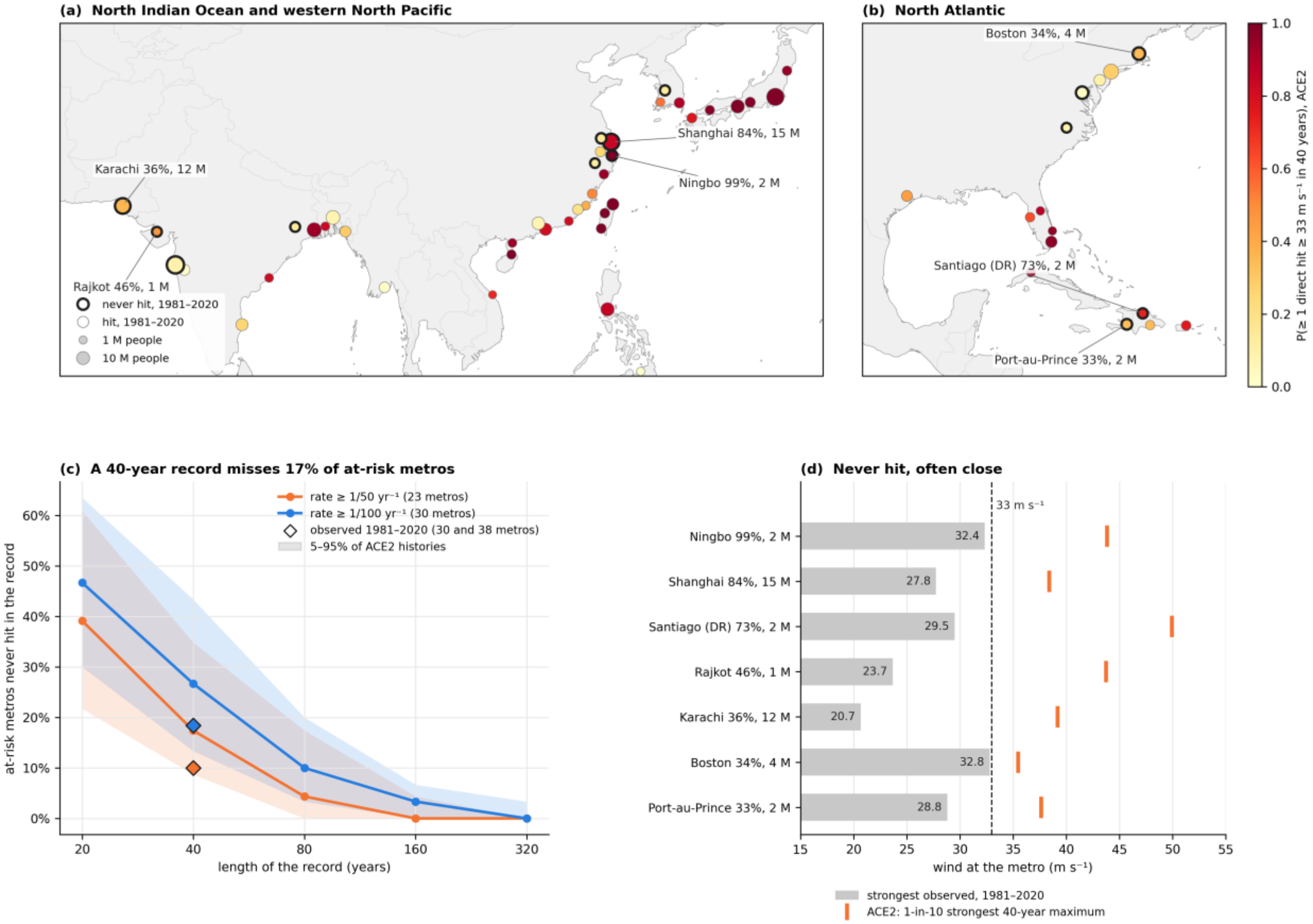

**Fig. S2. At-risk cities missed by a 40-year record.** (a, b) Metropolitan areas with at least 1 million people in (a) the North Indian Ocean and western North Pacific and (b) the North Atlantic, coloured by the ACE2 probability of at least one hurricane-force strike ($\geq 33$ m $s^{-1}$) in 40 years and sized by population. Thick outlines mark cities not struck in IBTrACS during 1981–2020, labelled with their probability and population where the probability is at least 0.25. (c) Fraction of at-risk cities, with a strike rate of at least once in 50 years (orange; 23 cities) or 100 years (blue; 30 cities), that are never struck in a record of a given length, treating each ACE2 member in turn as the record (median and 5–95% range). Diamonds show the observed record of 1981–2020, using the frequency-calibrated ACE2 at-risk sets. (d) For cities not struck in 1981–2020, the strongest wind reconstructed from IBTrACS (bars) and the 1-in-10 strongest 40-year maximum across ACE2 members (orange ticks). The dashed line marks 33 m $s^{-1}$.